\documentclass[11pt,a4paper]{article}

\usepackage[T1]{fontenc}
\usepackage[utf8]{inputenc}
\usepackage[margin=2.5cm]{geometry}
\usepackage{amsmath,amssymb,amsthm}
\usepackage{bm}
\usepackage{graphicx}
\usepackage{booktabs}
\usepackage{multirow}
\usepackage{enumitem}
\usepackage{url}
\usepackage[colorlinks=true,linkcolor=blue,citecolor=blue,urlcolor=blue]{hyperref}

\theoremstyle{plain}
\newtheorem{theorem}{Theorem}
\newtheorem{lemma}[theorem]{Lemma}
\newtheorem{proposition}[theorem]{Proposition}
\newtheorem{corollary}[theorem]{Corollary}
\theoremstyle{definition}
\newtheorem{definition}[theorem]{Definition}
\newtheorem{assumption}{Assumption}
\theoremstyle{remark}
\newtheorem{remark}[theorem]{Remark}
\newtheorem{example}[theorem]{Example}

\newcommand{\R}{\mathbb{R}}
\newcommand{\N}{\mathbb{N}}
\newcommand{\E}{\mathbb{E}}
\newcommand{\Hd}{\mathcal{H}}
\newcommand{\Nor}{\mathrm{Normal}}          
\newcommand{\simplex}{\Delta}
\newcommand{\interior}{\Delta^{\circ}}
\newcommand{\lpt}{\bm{\ell}}
\newcommand{\Lhat}{\hat L}
\newcommand{\KL}{\mathrm{KL}}
\newcommand{\Dir}{\mathrm{Dirichlet}}
\newcommand{\one}{\mathbf{1}}
\newcommand{\half}{\tfrac12}
\newcommand{\Jac}{\mathrm{D}}               
\newcommand{\kdf}{\kappa}                   
\DeclareMathOperator{\softmax}{softmax}
\DeclareMathOperator*{\LSE}{LSE}
\DeclareMathOperator{\supp}{supp}
\newcommand{\sd}[1]{{\scriptsize (#1)}}

\title{Likelinesses over generative underlying sets:\\
pushforward and Fisher-volume measures}
\author{Fernando A. Otero\\[2pt]
\small Departamento de Matemática, Facultad de Ingeniería,\\
\small Universidad Nacional de Mar del Plata, Argentina
\and
Lucas Guarracino\\[2pt]
\small Departamento de Matemática, Facultad de Ciencias Exactas y Naturales,\\
\small Universidad Nacional de Mar del Plata, Argentina}
\date{}

\begin{document}
\maketitle

\begin{abstract}
Lovegrove's likelinesses evaluate count patterns under a set of distributions. They require an underlying set of admissible distributions together with a measure on it; mathematically, they are the predictive quantities of a Bayesian model in which that measure plays the role of a prior on the set. We study underlying sets given as the image of a neural generator, so that the set can be learned from past data, and we compare two measures on the same set. The pushforward of Gaussian latent noise is easy to sample and can be fitted to data, but it depends on how the set is parameterised. The Fisher volume, the volume measure induced on the set by the Fisher metric and counted with multiplicity, is intrinsic. We show through the area formula that the Fisher volume depends only on the image of the generator and its multiplicity, so injective generators with the same image and finite positive total Fisher volume yield identical likelinesses; on the whole simplex it reduces to the Dirichlet(1/2) distribution, giving closed forms. We also prove that, as the counts grow, predictive points under two measures whose supports contain the information projection of the true distribution onto the set converge to that projection, while evidences differ by the log density ratio at that point when one measure has a continuous density with respect to the other; the measure is therefore a small-sample choice, and the set fixes the large-sample behaviour. Self-normalised importance sampling from the latent space estimates both measures. Experiments on synthetic categorical data illustrate the invariance, the convergence and the risk of each choice against Laplace's rule, Jeffreys' rule, Dirichlet mixtures and an oracle.
\end{abstract}


\section{Introduction}
\label{sec:intro}

Estimating the probabilities $f=(f_1,\dots,f_N)$ of $N$ categories from a few counts is a classical problem. The maximum-likelihood estimate assigns probability zero to every unseen category, and the usual remedy is a prior on the simplex. Laplace's rule of succession corresponds to the uniform Dirichlet prior and Jeffreys' rule to the $\Dir(1/2)$ prior \cite{jeffreys1946,kass1996}. Both commit to a fixed family, and there is a classical reason why. Johnson's sufficientness postulate \cite{johnson1932} requires that the predictive probability that the next observation falls in category $i$ depend on the observed counts only through $i$, the count of $i$ and the total count. Together with exchangeability, and provided there are at least three categories, it characterises the symmetric Dirichlet priors when the predictive function is the same for every category; Zabell's proof extends the result to asymmetric Dirichlet priors \cite{zabell1982}. Conjugate priors for exponential families admit an analogous characterisation through linear posterior expectations \cite{diaconis1979}. Departing from Dirichlet-type rules therefore means relaxing the postulate, as Gibbs-type priors do by letting predictions depend on the number of distinct values observed \cite{deblasi2013}, or replacing a single prior by a set of them, as in imprecise models of predictive inference \cite{decooman2008,decooman2015}. Either way, a richer description of which distributions are plausible is needed.

Lovegrove's likelinesses \cite{lovegrove2015,lovegrove2016} provide such a description. The analyst states an \emph{underlying set} $P$ of admissible distributions and a measure on it, and best estimates of probabilities are ratios of moments over $P$. The formulation separates two choices that a Bayesian prior bundles together: which distributions are possible, and how much weight each receives. In Lovegrove's examples the sets are specified by hand (general, ranked, step-down distributions) and sampled uniformly with respect to Lebesgue measure.

This paper makes the underlying set learnable and examines the second choice. We take $P$ to be the image of a neural generator $G\colon\R^d\to\simplex$ (with network parameters $\theta$), fitted to past distributions or to past counts. On such a set two measures arise naturally:
\begin{itemize}
  \item the \emph{pushforward} $\mu_G=G_{\#}\Nor(0,I_d)$, which is what sampling the generator provides and what fitting criteria shape;
  \item the \emph{Fisher volume} $\nu_G$, the volume measure induced on $P$ by the Fisher information metric (counted with multiplicity), which depends only on $P$, on its multiplicity and on the statistical model \cite{amari2000,cencov1982}.
\end{itemize}
The pushforward changes when the same set is parameterised differently; the Fisher volume does not. Our contributions are as follows.
\begin{enumerate}
  \item We define the Fisher volume of a generative underlying set through the Fisher--Rao embedding $f\mapsto 2\sqrt f$ and show, using the area formula, that it equals the Hausdorff measure of the embedded image counted with multiplicity (Theorem~\ref{thm:area}). Injective generators with the same image (and finite positive total Fisher volume) therefore give the same likelinesses, and on the whole simplex the normalised Fisher volume is the $\Dir(1/2)$ distribution (Proposition~\ref{prop:simplex}).
  \item We prove that predictive points under two measures on a compact underlying set whose supports contain the information projection of the true distribution converge to that projection, and that log evidences differ asymptotically by the log density ratio at that point when one measure has a continuous density with respect to the other (Theorem~\ref{thm:asymp}). The measure is a small-sample choice; the set alone determines the limit, including the irreducible risk when the truth lies outside the set.
  \item We give a self-normalised importance-sampling estimator of both measures from the latent space, and two criteria to fit the set: maximum mean discrepancy in the Fisher--Rao embedding and maximum evidence.
  \item We illustrate the results on synthetic data: exact and approximate invariance, convergence of the two measures, and predictive risk against Laplace's rule, Jeffreys' rule, Dirichlet mixtures and an oracle.
\end{enumerate}

\paragraph{In plain words.} A likeliness answers the question: having seen the counts $h$, how probable is it that the next draws produce the counts $g$? To answer it one needs (a) a set $P$ of distributions regarded as possible and (b) a measure on $P$ saying how much weight each of them receives. Here $P$ is learned: it is the set of all outputs of a neural generator. For the weights there are two natural candidates. The \emph{pushforward} draws Gaussian noise and sends it through the generator; it is easy to sample, but it changes if the same set is reparameterised. The \emph{Fisher volume} measures the set through its own geometry (its ``area'' for the Fisher metric), so it depends only on the shape of the set. When many observations are available the choice of weights stops mattering and only the set matters.

Section~\ref{sec:likelinesses} reviews likelinesses. Section~\ref{sec:generative} defines generative underlying sets and the two measures and proves the invariance results. Section~\ref{sec:asymptotic} contains the asymptotic comparison. Section~\ref{sec:estimation} covers estimation and fitting, Section~\ref{sec:numerical} the experiments and Section~\ref{sec:discussion} the discussion. The main symbols are collected in Table~\ref{tab:notation}.

\begin{table}[t]
\centering
\small
\begin{tabular}{@{}lp{0.78\textwidth}@{}}
\toprule
Symbol & Meaning\\
\midrule
$N$ & number of categories\\
$\mathcal{A}$ & $\{f\in\R^N: \sum_i f_i=1\}$\\
$\simplex,\ \interior$ & probability simplex in $\R^N$ and its interior relative to $\mathcal{A}$\\
$g,h\in\N^N$ & integrams (vectors of counts); $|g|=\sum_i g_i$, $f^g=\prod_i f_i^{g_i}$, $M(g)=|g|!/\prod_i g_i!$\\
$P,\ \mu$ & underlying set of admissible distributions and a measure on it\\
$L_{P,\mu}(g\mid h)$ & likeliness of $g$ given $h$ (Definition~\ref{def:likeliness})\\
$\lpt_{P,\mu}(h)$ & L-point: vector of likelinesses of the unit integrams given $h$\\
$G\colon\R^d\to\interior$ & generator (neural network), $d\le N-1$; $P_G$ its generative set\\
$\mu_G$ & pushforward of $\Nor(0,I_d)$ under $G$\\
$\psi(f)=2\sqrt f$ & Fisher--Rao embedding of $\interior$ onto the orthant $S_+$ of the sphere of radius $2$\\
$\rho_G(z)$ & Fisher volume density in latent coordinates (Definition~\ref{def:fisher})\\
$\nu_G,\ V_G,\ \bar\nu_G$ & Fisher volume measure, its total mass, and its normalisation\\
$n_G(y)$ & multiplicity of $\psi\circ G$ at $y$\\
$\Hd^d$ & $d$-dimensional Hausdorff measure on $\R^N$\\
\bottomrule
\end{tabular}
\caption{Main notation.}
\label{tab:notation}

\end{table}

\section{Likelinesses}
\label{sec:likelinesses}

Let $\N=\{0,1,2,\dots\}$, $\simplex=\{f\in\R^N: f_i\ge 0,\ \sum_i f_i=1\}$ and $\interior$ its interior relative to $\mathcal{A}=\{f\in\R^N: \sum_i f_i=1\}$. An \emph{integram} (Lovegrove's term) is a vector of counts $g\in\N^N$, with $|g|=\sum_i g_i$, $f^g=\prod_i f_i^{g_i}$ (with the convention $0^0=1$) and multinomial coefficient $M(g)=|g|!/\prod_i g_i!$. We write $e_i$ for the $i$th unit integram and $0$ for the empty one.

\begin{definition}[Likeliness]\label{def:likeliness}
Let $P\subseteq\simplex$ be a Borel set and $\mu$ a finite non-zero Borel measure on $P$. For integrams $g,h$ with $\int_P f^h\,d\mu >0$, the likeliness of $g$ given $h$ is
\begin{equation}
  L_{P,\mu}(g\mid h) = M(g)\,\frac{\int_P f^{g+h}\,d \mu}{\int_P f^{h}\, d \mu}.
  \label{eq:likeliness}
\end{equation}
\end{definition}

The \emph{L-point} is the vector $\lpt_{P,\mu}(h)=\big(L_{P,\mu}(e_1\mid h),\dots,L_{P,\mu}(e_N\mid h)\big)=\int \, f^h f \, d \mu \big/\!\int f^h d \mu$; by Lemma~\ref{lem:structure}(i) with $\omega=1$ it is a probability vector. The \emph{evidence} of $h$ is $L_{P,\mu}(h\mid 0)=M(h)\int f^h\, d \mu /\mu(P)$; it is the instance of~\eqref{eq:likeliness} with $g:=h$ and $h:=0$, since $\int f^0\,d\mu=\mu(P)$.

The definition is invariant to rescaling $\mu$, so only the normalised measure $\mu/\mu(P)$ matters. Moreover, the integrals in~\eqref{eq:likeliness} only see $\mu$ itself: if $\mu$ is a measure on $\simplex$ with $\mu(\simplex\setminus P)=0$, the value of $L_{P,\mu}$ does not depend on the choice of such a $P$, and we may write $L_\mu$.

For $P=\simplex$ and $\mu=\Dir(\alpha)$,
\[
  L(g\mid h) = M(g)\,\frac{B(\alpha+h+g)}{B(\alpha+h)},\qquad
  \lpt(h)_i = \frac{\alpha_i+h_i}{|\alpha|+|h|},
\]
where $B$ is the multivariate beta function; $\alpha=\one$ gives Laplace's rule and $\alpha=\half\one$ Jeffreys' rule.

\begin{remark}[Bayesian reading]\label{rem:bayes}
Normalise $\mu$ to a probability measure and put $d \pi_h \propto f^h d\mu$. Then $L_{P,\mu}(g\mid h)=M(g)\int f^g\,d\pi_h$ is the posterior predictive probability of observing the counts $g$ in $|g|$ further draws after having observed $h$, if $\mu$ is read as a prior on $P$; the L-point is the posterior mean of $f$, and the evidence is the marginal probability of the counts $h$. What the framework makes explicit is the separation between the set $P$ (the support of the prior) and the weights given to its elements (the measure $\mu$). This is the reading used in the proof of Theorem~\ref{thm:asymp}.
\end{remark}

The following structural identities are part of Lovegrove's framework; we record them with a short proof because the argument uses nothing about $\mu$.

\begin{lemma}\label{lem:structure}
For every $P$, every finite measure $\mu$ and every $h$ with $\int f^h\,d\mu>0$:
\begin{enumerate}[label=(\roman*)]
  \item (normalisation) $\sum_{|g|=\omega} L_{P,\mu}(g\mid h)=1$ for every $\omega\in\N$;
  \item (chain rule) $\displaystyle L_{P,\mu}(g+g'\mid h)=\frac{M(g+g')}{M(g)M(g')}\,L_{P,\mu}(g\mid h)\,L_{P,\mu}(g'\mid h+g)$ whenever the right side is defined, that is, whenever $\int f^{h}d\mu>0$ and $\int f^{h+g}d\mu>0$.
\end{enumerate}
\end{lemma}

\begin{proof}
By the multinomial theorem $\sum_{|g|=\omega}M(g)f^g=(\sum_i f_i)^\omega=1$ on $\simplex$; integrating against $f^h\mu(df)$ gives (i). For (ii), write $Z(x)=\int f^x\,d\mu$. Since the factors $M(g)M(g')$ cancel, the right side equals $M(g+g')\,\frac{Z(g+h)}{Z(h)}\,\frac{Z(g'+g+h)}{Z(g+h)}=M(g+g')\,\frac{Z(g+g'+h)}{Z(h)}$, which is the left side.
\end{proof}

In particular, the identities hold for any discrete measure $\sum_s w_s\delta_{f_s}$ with $f_s\in\simplex$ and $ w_s \geq 0$ not all zero, so a Monte Carlo estimator that uses the same weighted draws in numerator and denominator satisfies them exactly. We use this in Section~\ref{sec:estimation} as a correctness check; computational aspects are developed in a companion paper.

\section{Generative underlying sets and two measures}
\label{sec:generative}

\subsection{Generators}

A \emph{generator} is a $C^1$ map $G\colon\R^d\to\interior$ with $d\le N-1$. In our experiments $G(z)=(1-\varepsilon)\softmax(m_\theta(z))+\frac{\varepsilon}{N} \one$, where $m_\theta$ is a multilayer perceptron with layer normalisation \cite{ba2016} and $\varepsilon\in[0,1)$. When $\varepsilon>0$ the image lies in $\simplex_\varepsilon=\{f\in\simplex: f_i\ge\varepsilon/N\ \text{for all } i\}$, a compact subset of $\interior$ on which $\log f$ is bounded. The \emph{generative underlying set} is $P_G=\overline{G(\R^d)}$, a closed (hence Borel) subset of $\simplex$; when $\varepsilon>0$ it is compact and contained in $\simplex_\varepsilon$. When the dependence on the network parameters $\theta$ matters (Section~\ref{sec:estimation}) we write $G_\theta$ and $\mu_\theta=\mu_{G_\theta}$.

\subsection{The pushforward measure}

The pushforward $\mu_G=G_{\#}\Nor(0,I_d)$ assigns to a Borel set $A$ the mass $\Pr\{G(Z)\in A\}$ with $Z\sim\Nor(0,I_d)$; equivalently, it is the image under $G$ of the Gaussian measure $\varphi_d(z)\,dz$ on $\R^d$, where $\varphi_d$ is the standard normal density. It is a probability measure on $P_G$ that can be sampled exactly by drawing $Z$. It is \emph{extrinsic}: if $\phi$ is a diffeomorphism of $\R^d$ then $G\circ\phi$ has the same image, but in general $(G\circ\phi)_{\#}\Nor(0,I_d)\neq G_{\#}\Nor(0,I_d)$. Likelinesses computed under $\mu_G$ thus depend on the parameterisation as well as on the set.

\subsection{The Fisher volume}

For the categorical model, the Fisher information of a single observation, in the chart $(f_1,\dots,f_{N-1})$ of $\interior$ (with $f_N=1-\sum_{i<N}f_i$), is the $(N-1)\times(N-1)$ matrix
\[
  I(f)=\mathrm{diag}(1/f_1,\dots,1/f_{N-1})+\one\one^\top/f_N .
\]
A tangent vector is $v=(v_1,\dots,v_{N-1})$; we complete it with $v_N=-\sum_{i<N}v_i$, so that $\sum_{i=1}^N v_i=0$. Then
\[
  v^\top I(f)\,v=\sum_{i<N}\frac{v_i^2}{f_i}+\frac{\big(\sum_{i<N}v_i\big)^2}{f_N}=\sum_{i=1}^N\frac{v_i^2}{f_i}.
\]
Let $S_+=\{y\in\R^N:\ \|y\|_2=2,\ y_i>0\ \text{for all } i\}$ be the open positive orthant of the sphere of radius $2$, and
\[
  \psi\colon\interior\to\R^N,\qquad \psi(f)=2\sqrt f=(2\sqrt{f_1},\dots,2\sqrt{f_N}).
\]
Since $\sum_i(2\sqrt{f_i})^2=4$, $\psi$ maps $\interior$ diffeomorphically onto $S_+$, and $d\psi(f)\,v=(v_i/\sqrt{f_i})_{i=1}^N$, so that $\|d\psi(f)\,v\|_2^2=\sum_i v_i^2/f_i=v^\top I(f)\,v$. In other words, $\psi$ is an isometry from $(\interior,I)$ onto $S_+$ with the metric induced by $\R^N$ \cite[Sec.~2.2]{amari2000}.
The Fisher--Rao distance is the arc length (great-circle distance) on $S_+$, namely $2\arccos\sum_i\sqrt{f_ig_i}$ between $f$ and $g$; the chord is $\|\psi(f)-\psi(g)\|_2=2\|\sqrt f-\sqrt g\|_2=2\sqrt2\,d_H(f,g)$, where $d_H(f,g)=\tfrac1{\sqrt2}\|\sqrt f-\sqrt g\|_2$ is the Hellinger distance.

\begin{definition}[Fisher volume of a generator]\label{def:fisher}
Let $F=\psi\circ G\colon\R^d\to\R^N$ and let $\Jac F(z)\in\R^{N\times d}$ be its Jacobian matrix at $z$. Put $\rho_G(z)=\sqrt{\det\big(\Jac F(z)^\top\,\Jac F(z)\big)}$. The \emph{Fisher volume} of $G$ is the measure
\[
  \nu_G(A)=\int_{\R^d}\one\{G(z)\in A\}\,\rho_G(z)\,dz,\qquad A\subseteq\interior\ \text{Borel},
\]
with \emph{total Fisher volume} $V_G=\nu_G(\interior)\in[0,\infty]$. When $0<V_G<\infty$, the normalised Fisher volume is $\bar\nu_G=\nu_G/V_G$.
\end{definition}

The matrix $\Jac F^\top\Jac F$ is the pullback of the Fisher metric to the latent space, that is, the Fisher information matrix of the sub-model $\{\mathrm{Cat}(G(z))\}$ in the coordinates $z$, so $\rho_G(z)\,dz$ is the Riemannian volume element in latent coordinates (Jeffreys' density of that sub-model). If $G$ is an injective immersion, $\nu_G$ is the Riemannian volume of the image; in general it is the volume counted with multiplicity (Theorem~\ref{thm:area}). Note that $\nu_G=G_{\#}(\rho_G\,dz)$ while $\mu_G=G_{\#}(\varphi_d\,dz)$: both measures are images under $G$ of measures on the latent space, and they differ in the latent measure that is used. The next theorem makes the intrinsic nature of $\nu_G$ precise. Let $\Hd^d$ denote $d$-dimensional Hausdorff measure on $\R^N$ (normalised so that it coincides with the surface measure on $d$-dimensional $C^1$ submanifolds) and $n_G(y)=\#\{z\in\R^d:\psi(G(z))=y\}$ the multiplicity function of $\psi\circ G$.

\begin{theorem}[Area formula representation]\label{thm:area}
Let $G\colon\R^d\to\interior$ be $C^1$ with $d\le N-1$. For every Borel set $A\subseteq\interior$,
\begin{equation}
  \nu_G(A)=\int_{\psi(A)} n_G(y)\,\Hd^d(dy).
  \label{eq:area}
\end{equation}
Consequently:
\begin{enumerate}[label=(\roman*)]
  \item if $G_1,G_2\colon\R^d\to\interior$ are $C^1$ (with the same latent dimension $d$) and $n_{G_1}=n_{G_2}$ $\Hd^d$-almost everywhere, then $\nu_{G_1}=\nu_{G_2}$;
  \item in particular, injective generators with the same image have the same Fisher volume, and $\nu_{G\circ\phi}=\nu_G$ for every $C^1$ diffeomorphism $\phi$ of $\R^d$;
  \item if $\nu_{G_1}=\nu_{G_2}$ (in particular, in cases (i) and (ii)) and $0<V_{G_1}<\infty$, then $\bar\nu_{G_1}=\bar\nu_{G_2}$, and every likeliness, L-point and evidence computed under $\bar\nu_{G_1}$ equals the one computed under $\bar\nu_{G_2}$.
\end{enumerate}
\end{theorem}

\begin{proof}
The map $F=\psi\circ G\colon\R^d\to\R^N$ is $C^1$, hence locally Lipschitz, and its Jacobian in the sense of the area formula, $\sqrt{\det(\Jac F^\top\Jac F)}$, is $\rho_G$. Cover $\R^d$ by countably many closed balls $K_k$ on which $F$ is Lipschitz and set $E_k=K_k\setminus\bigcup_{j<k}K_j$. The area formula \cite[Thm.~3.2.3]{federer1969}, \cite[Thm.~3.9]{evans2015}, applied to $F$ on $E_k\cap G^{-1}(A)$ gives
\[
  \int_{E_k}\one\{G(z)\in A\}\,\rho_G(z)\,dz=\int_{\R^N}\#\{z\in E_k: G(z)\in A,\ F(z)=y\}\,\Hd^d(dy).
\]
Summing over $k$ by monotone convergence, and using that $\psi$ is injective, so that $G(z)\in A$ and $F(z)=y$ hold if and only if $F(z)=y$ and $y\in\psi(A)$, yields~\eqref{eq:area}. Statement (i) is immediate. For (ii), an injective $G$ has $n_G=\one_{\psi(G(\R^d))}$, which depends only on the image, and $G\circ\phi$ has the same multiplicity function as $G$ because $\phi$ is a bijection. For (iii), equal measures have equal total mass and equal normalisations, and likelinesses, L-points and evidences depend on the measure only through its normalised version (see the remark after Definition~\ref{def:likeliness}).
\end{proof}

\begin{remark}[Coverage ratio]\label{rem:coverage}
Let $d=N-1$. Then $\psi(P_G)\subseteq S_+$ and~\eqref{eq:area} gives $V_G=\int_{S_+}n_G\,d\Hd^{N-1}$. Put $c_G=V_G/\Hd^{N-1}(S_+)$. Since $n_G\ge1$ on $\psi(G(\R^d))$, $c_G$ is an \emph{upper bound} for the fraction of the Fisher volume of the simplex that is covered by the image of $G$, and it equals that fraction when $G$ is injective. Hence $c_G=1$ for an injective generator onto the whole simplex, and $c_G<1$ always indicates that part of the simplex is not covered. Conversely, $c_G\ge1$ does not guarantee full coverage: if $G$ folds the latent space onto itself, $c_G$ can exceed $1$ (a generator that covers half of the simplex twice has $c_G=1$). We report $c_G$ in Section~\ref{sec:numerical}.
\end{remark}

\begin{proposition}[The whole simplex]\label{prop:simplex}
Let $d=N-1$ and let $G$ be an injective $C^1$ map from $\R^{N-1}$ onto $\interior$. Then $V_G=\Hd^{N-1}(S_+)=\pi^{N/2}/\Gamma(N/2)$ and $\bar\nu_G=\Dir(\half,\dots,\half)$. Hence
\[
  L_{\simplex,\bar\nu_G}(g\mid h)=M(g)\,\frac{B(h+g+\half\one)}{B(h+\half\one)},\qquad
  \lpt(h)_i=\frac{h_i+\half}{|h|+N/2}.
\]
\end{proposition}

\begin{proof}
Here $n_G=\one_{S_+}$, so by Theorem~\ref{thm:area}, $\nu_G(A)=\Hd^{N-1}(\psi(A))$, the surface measure of $\psi(A)$ on the sphere of radius 2. In the chart $(f_1,\dots,f_{N-1})$ this surface measure has density $\sqrt{\det I(f)}$ with respect to Lebesgue measure, because $\psi$ is an isometry for $I$. By the matrix determinant lemma, $\det(D+c\,\one\one^\top)=\det D\,(1+c\,\one^\top D^{-1}\one)$ with $D=\mathrm{diag}(1/f_i)_{i<N}$ and $c=1/f_N$, so
\[
  \det I(f)=\prod_{i<N}f_i^{-1}\Big(1+\sum_{i<N}\frac{f_i}{f_N}\Big)=\prod_{i=1}^{N}f_i^{-1},
\]
and $\nu_G$ has density $\prod_{i=1}^N f_i^{-1/2}$, the unnormalised $\Dir(\half)$ density. Its total mass is $B(\half\one)=\Gamma(\half)^N/\Gamma(N/2)=\pi^{N/2}/\Gamma(N/2)$, which equals the area of the positive orthant of the sphere of radius 2 in $\R^N$: the sphere of radius $r$ has area $2\pi^{N/2}r^{N-1}/\Gamma(N/2)$ and the open orthant is a fraction $2^{-N}$ of it, so the area is $2^{N-1}\cdot2^{-N}\cdot2\pi^{N/2}/\Gamma(N/2)$. The closed forms follow from Section~\ref{sec:likelinesses}.
\end{proof}

\begin{example}\label{ex:alr}
The additive log-ratio map $G(z)=\softmax(z_1,\dots,z_{N-1},0)$ \cite{aitchison1986} is a diffeomorphism of $\R^{N-1}$ onto $\interior$. So is $G\circ\phi$ with $\phi(z)_j=z_j+z_j^3/3$, because each component of $\phi$ is a strictly increasing bijection of $\R$ with derivative $1+z_j^2>0$. The pushforwards of $\Nor(0,I)$ under the two maps are different logistic-normal-type distributions, but by Proposition~\ref{prop:simplex} both have Fisher volume $\Dir(\half)$. Section~\ref{sec:numerical} uses this pair as an exact test of Theorem~\ref{thm:area}.
\end{example}

\begin{remark}\label{rem:density}
When $G$ is an injective immersion, both $\mu_G$ and $\nu_G$ are, after embedding through $\psi$, absolutely continuous with respect to $\Hd^d$ on $\psi(G(\R^d))$, and the relative density of the pushforward with respect to the Fisher volume is
\[
  \frac{d\mu_G}{d\nu_G}\big(G(z)\big)=\frac{\varphi_d(z)}{\rho_G(z)},
\]
where $\varphi_d$ is the standard normal density. The pushforward thus concentrates where the generator contracts the latent space (small $\rho_G$) and where the latent density is high; the Fisher volume removes both effects. Fitting $G$ to data shapes $\mu_G$ directly, whereas under $\bar\nu_G$ the data shape only the set, and the weights (that is, this relative density) are fixed by the geometry of the statistical model.
\end{remark}

\section{Asymptotic agreement of measures}
\label{sec:asymptotic}

The two measures give different likelinesses for small samples. The next result shows that the difference disappears as the counts grow, provided both measures charge the relevant point of the set. Let $f^*\in\simplex$ be the true distribution and, for $f\in\interior$,
\[
  D(f)=\KL(f^*\,\|\,f)=\sum_i f_i^*\log\frac{f_i^*}{f_i}.
\]

\begin{assumption}\label{ass:compact}
$P\subseteq\simplex_\varepsilon$ is compact for some $\varepsilon>0$, $D$ has a unique minimiser $f^\circ$ on $P$, and $\mu,\nu$ are Borel probability measures on $P$ with $f^\circ\in\supp\mu\cap\supp\nu$.
\end{assumption}

The point $f^\circ$ is the information projection of $f^*$ onto $P$; it equals $f^*$ when $f^*\in P$.

\begin{theorem}\label{thm:asymp}
Let Assumption~\ref{ass:compact} hold and let $(h_n)$ be integrams with $|h_n|=n$ and $h_n/n\to f^*$. Define the probability measures $\pi_n^\mu(df)\propto f^{h_n}\mu(df)$ and $\pi_n^\nu$ likewise. Then:
\begin{enumerate}[label=(\roman*)]
  \item $\pi_n^\mu$ and $\pi_n^\nu$ converge weakly to $\delta_{f^\circ}$; in particular $\lpt_{P,\mu}(h_n)\to f^\circ$ and $\lpt_{P,\nu}(h_n)\to f^\circ$, and $L_{P,\mu}(g\mid h_n)-L_{P,\nu}(g\mid h_n)\to 0$ for every fixed $g$, both converging to $M(g)\,(f^\circ)^g$;
  \item if moreover $\mu\ll\nu$ with a density $r=d\mu/d\nu$ that is continuous on $P$, then
  \[
    \log L_{P,\mu}(h_n\mid 0)-\log L_{P,\nu}(h_n\mid 0)\longrightarrow\log r(f^\circ).
  \]
\end{enumerate}
\end{theorem}

\begin{proof}
Write $f^{h_n}=\exp\{n\,\ell_n(f)\}$ with $\ell_n(f)=\sum_i(h_{n,i}/n)\log f_i$, and let $\ell(f)=\sum_i f_i^*\log f_i=-D(f)-H(f^*)$, where $H$ is the Shannon entropy. On $P\subseteq\simplex_\varepsilon$ we have $|\log f_i|\le\log(N/\varepsilon)$, hence $\sup_P|\ell_n-\ell|\le\|h_n/n-f^*\|_1\log(N/\varepsilon)\to 0$. The function $\ell$ is continuous on $P$ with unique maximiser $f^\circ$.

Fix an open neighbourhood $U$ of $f^\circ$. By compactness and uniqueness, $\delta=\ell(f^\circ)-\sup_{P\setminus U}\ell>0$. Choose an open $W\subseteq U$ containing $f^\circ$ with $\ell>\ell(f^\circ)-\delta/4$ on $W$; then $\mu(W)>0$ because $f^\circ\in\supp\mu$. For $n$ large enough that $\sup_P|\ell_n-\ell|<\delta/4$,
\[
  \pi_n^\mu(P\setminus U)\le\frac{\int_{P\setminus U}e^{n\ell_n}\,d\mu}{\int_W e^{n\ell_n}\,d\mu}
  \le\frac{e^{n(\ell(f^\circ)-3\delta/4)}}{\mu(W)\,e^{n(\ell(f^\circ)-\delta/2)}}
  =\frac{e^{-n\delta/4}}{\mu(W)}\to 0.
\]
Hence $\pi_n^\mu\Rightarrow\delta_{f^\circ}$, and the same holds for $\nu$. Since $P$ is compact, $\int\phi\,d\pi_n^\mu\to\phi(f^\circ)$ for every continuous $\phi$; taking $\phi(f)=f$ gives the L-points and $\phi(f)=M(g)f^g$ gives $L(g\mid h_n)=M(g)\int f^g\,d\pi_n$, which proves (i). For (ii),
\[
  \frac{L_{P,\mu}(h_n\mid 0)}{L_{P,\nu}(h_n\mid 0)}=\frac{\int f^{h_n}r\,d\nu}{\int f^{h_n}d\nu}=\int r\,d\pi_n^\nu\to r(f^\circ),
\]
by (i) applied to the continuous function $r$.
\end{proof}

Theorem~\ref{thm:asymp} is a likeliness analogue of the classical result that posteriors under a misspecified model concentrate on the Kullback--Leibler projection \cite{berk1966,kleijn2012}; its content here is the comparison between measures on a fixed set. Three consequences guide the use of generative sets.

\begin{corollary}\label{cor:consequences}
Under Assumption~\ref{ass:compact}:
\begin{enumerate}[label=(\roman*)]
  \item The choice between the pushforward and the Fisher volume affects predictions only at finite $n$; the difference of the L-points tends to zero.
  \item The asymptotic Kullback--Leibler risk of the L-point equals $D(f^\circ)=\min_{f\in P}\KL(f^*\|f)$, which is positive when $f^*\notin P$. A learned set that misses part of the support of the data-generating process has an irreducible risk floor that no measure removes; Laplace's and Jeffreys' rules, whose set is the whole simplex, have none.
  \item Comparing two measures on the same set by Bayes factor is asymptotically a comparison of their densities at $f^\circ$; comparing two sets is dominated by $n\,[D_2(f_2^\circ)-D_1(f_1^\circ)]$, which favours the set closer to $f^*$ in Kullback--Leibler divergence.
\end{enumerate}
\end{corollary}

\begin{proof}
(i) and the first part of (ii) are restatements of Theorem~\ref{thm:asymp}, using that $\KL(f^*\|\cdot)$ is continuous on $\simplex_\varepsilon$. For Laplace's and Jeffreys' rules the L-point $(h_{n,i}+\alpha_i)/(n+|\alpha|)$ converges to $f^*$ directly, so their risk tends to zero. For (iii), apply the proof of Theorem~\ref{thm:asymp} to each set: $n^{-1}\log\int f^{h_n}d\mu\to\ell(f^\circ)$, so $n^{-1}$ times the log Bayes factor between sets converges to $D_2(f_2^\circ)-D_1(f_1^\circ)$.
\end{proof}

\section{Estimation and fitting}
\label{sec:estimation}

\subsection{Self-normalised estimation of both measures}

Both measures are integrated by importance sampling from the latent space. Given draws $z_s\sim q$ and weights $w_s\ge 0$, let $f_s=G(z_s)$ and approximate $\mu$ by the discrete measure $\sum_s w_s\delta_{f_s}$:
\begin{itemize}
  \item pushforward: $q=\Nor(0,I_d)$ and $w_s=1$;
  \item Fisher volume: $q$ a multivariate Student-$t$ density with $\kdf$ degrees of freedom and scale $\sigma$, and $w_s=\rho_G(z_s)/q(z_s)$.
\end{itemize}
Likelinesses are then computed by~\eqref{eq:likeliness} with the same weighted draws in numerator and denominator, in the log domain:
\[
  \log\Lhat(g\mid h)=\log M(g)+\LSE_s\big[(g+h)\cdot\log f_s+\log w_s\big]-\LSE_s\big[h\cdot\log f_s+\log w_s\big],
\]
where $\LSE$ is the log-sum-exp. The unknown normalising constant of the weights cancels in every ratio, and by Lemma~\ref{lem:structure} the estimate satisfies normalisation and the chain rule exactly for any sample size. The quantity $\sum_s w_s/S$ estimates $V_G$, which gives the coverage ratio of Remark~\ref{rem:coverage}. The Jacobians $\Jac F(z_s)$ are obtained by automatic differentiation. We monitor Kong's effective sample size $(\sum_s w_s)^2/\sum_s w_s^2$ \cite{kong1992,owen2013}, both of the weights $w_s$ and of the products $w_s f_s^h$.

\begin{remark}[Choice of proposal]\label{rem:proposal}
With layer normalisation the first hidden layer of $m_\theta$ depends asymptotically only on the direction of $z$, so $G$ is asymptotically constant along rays and, heuristically, $\rho_G(z)$ decays like $|z|^{-(d+1)}$. A Gaussian proposal then gives weights with infinite variance. For a Student-$t$ proposal the weights grow like $|z|^{\kdf-1}$, and their second moment is finite when $\kdf<2$. We use $\kdf=1$ and $\sigma=2$ throughout.
\end{remark}

\begin{table}[t]
\centering
\small
\begin{tabular}{lccccc}
\toprule
Underlying measure & MAE $\log\Lhat$ & $\max|\Delta\log\Lhat|$ & $\max|\Delta\hat{\lpt}|$ & chain-rule residual & $|\sum\Lhat-1|$\\
\midrule
$\Dir(1)$ (Laplace) & 0.0073 & 0.023 & 0.0048 & $1.1\times10^{-14}$ & $3.1\times10^{-15}$\\
$\Dir(\half)$ (Jeffreys) & 0.0169 & 0.057 & 0.0054 & $1.1\times10^{-14}$ & $2.2\times10^{-16}$\\
$\Dir(3,1,1,1,\half,2)$ & 0.0122 & 0.055 & 0.0063 & $7.1\times10^{-15}$ & $1.1\times10^{-16}$\\
\bottomrule
\end{tabular}
\caption{Estimator validation on the whole simplex ($N=6$, 64 pairs, $S=2^{17}$). The structural identities hold to round-off for every sample size; the remaining columns are Monte Carlo errors.}
\label{tab:validation}
\end{table}

\subsection{Fitting the set}

Two criteria are used, depending on what is observed.

\emph{Distributions observed.} Given past distributions $f_1,\dots,f_J$, we minimise the unbiased squared maximum mean discrepancy \cite{gretton2012,li2015} between $\{\sqrt{G(z_k)}\}$ and $\{\sqrt{f_j}\}$, with a sum of Gaussian kernels of bandwidths $0.05,0.1,0.2,0.4,0.8$. The square-root map is the Fisher--Rao embedding up to the factor 2, so the criterion compares sets in the geometry of Section~\ref{sec:generative}. A pairwise squared error between $G(z)$ and a randomly chosen $f_j$ would instead be minimised by the constant map onto the mean, collapsing the set to a point.

\emph{Only counts observed.} Given past integrams $h_1,\dots,h_J$, we maximise the average log evidence under the pushforward,
\[
  \frac1J\sum_{j=1}^{J}\Big[\log M(h_j)+\log\frac1S\sum_{s=1}^{S}G_\theta(z_s)^{h_j}\Big],\qquad z_s\sim\Nor(0,I_d),
\]
with reparameterised draws. By Jensen's inequality the inner term is a lower bound on $\log\E_{\mu_\theta}[f^{h_j}]$ whose bias decreases with $S$, as in importance-weighted autoencoders with the prior as proposal \cite{burda2016}. This is type-II maximum likelihood, or empirical Bayes \cite{good1965,robbins1956}, over a neural family of underlying sets.

Both criteria fit the pushforward. A generator fitted by either can afterwards be evaluated with its Fisher volume, which keeps the learned set and discards the learned weights; Section~\ref{sec:numerical} compares the two evaluations.

\section{Numerical study}
\label{sec:numerical}

\paragraph{Setup.} All computations run on a CPU with PyTorch, so they can be reproduced on a laptop. Generators are multilayer perceptrons with two hidden layers of 128 units, layer normalisation and SiLU activations, trained with Adam \cite{kingma2015} (learning rate $2\times10^{-3}$, cosine schedule, 1500 iterations; batch 512 for the MMD criterion; batch 256 with $S=2048$ latent draws for the evidence criterion). We use $\varepsilon=0$: with layer normalisation the image of the generator is in practice bounded away from the faces of the simplex (Remark~\ref{rem:proposal}), which is what Assumption~\ref{ass:compact} requires. Pushforward quadratures use $S=2^{17}$ Gaussian draws; Fisher-volume quadratures use the Student-$t$ proposal of Remark~\ref{rem:proposal} with $S=2^{17}$ draws. Experiments with trained generators are repeated with three seeds and reported as mean (standard deviation).

\subsection{Validation against closed forms}

For three Dirichlet measures on the simplex with $N=6$ we draw 64 random pairs $(g,h)$ with $g_i\in\{0,1,2\}$ and $h_i\in\{0,\dots,5\}$ and compare the Monte Carlo estimates ($S=2^{17}$ exact Dirichlet draws) with the closed forms. Table~\ref{tab:validation} shows Monte Carlo errors of order $10^{-2}$ in $\log L$ and $10^{-3}$ in the L-point, while the chain-rule residual and the normalisation error sit at the level of floating-point round-off, as Lemma~\ref{lem:structure} predicts for an estimator with shared draws.

\begin{table}[t]
\centering
\small
\begin{tabular}{lcccc}
\toprule
Generator & \multicolumn{2}{c}{MAE of $\log\Lhat$ against $\Dir(\half)$} & ratio $c_G=V_G/\Hd^5(S_+)$ & ESS of weights\\
\cmidrule(lr){2-3}
 & pushforward & Fisher volume & & \\
\midrule
ALR (exact) & 0.796 & 0.013 & 1.002 & 92752\\
cubic ALR (exact) & 0.627 & 0.029 & 1.008 & 7328\\
\quad difference between the two & 0.215 & 0.031 & & \\
\midrule
fitted to $\Dir(1)$ & $0.436\pm0.008$ & $0.182\pm0.011$ & $0.530\pm0.010$ & 54797\\
fitted to $\Dir(3,1,1,1,\half,2)$ & $0.683\pm0.017$ & $0.276\pm0.013$ & $0.396\pm0.007$ & 55487\\
\quad difference between the two & $0.509\pm0.015$ & $0.145\pm0.018$ & & \\
\bottomrule
\end{tabular}
\caption{Pushforward and Fisher-volume likelinesses compared with $\Dir(\half)$ on 200 pairs ($N=6$, $d=5$). Top: exact diffeomorphisms of $\R^5$ onto the simplex (Example~\ref{ex:alr}), $S=2^{21}$. Bottom: generators fitted by MMD, $S=2^{17}$, three seeds. ``Difference between the two'' is the mean absolute difference between the two generators' log-likelinesses. ESS is the effective sample size of the Fisher weights. The ratio $c_G$ (Remark~\ref{rem:coverage}) bounds from above the covered fraction of the Fisher volume of the simplex.}
\label{tab:invariance}
\end{table}

\subsection{Recovery of a known set}

\begin{figure}[t]
\centering
\includegraphics[width=\textwidth]{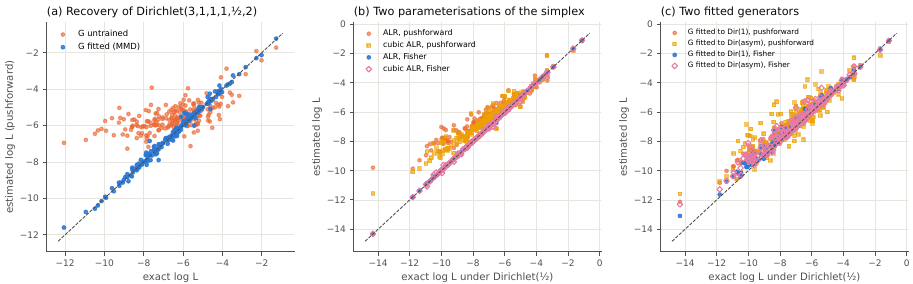}
\caption{(a) Log-likelinesses of a generator fitted to $\Dir(3,1,1,1,\half,2)$, before and after training, against the exact values. (b) Two exact parameterisations of the simplex: pushforward estimates disagree with each other and with $\Dir(\half)$; Fisher-volume estimates fall on the diagonal. (c) The same comparison for two fitted generators, whose images differ.}
\label{fig:invariance}
\end{figure}

A generator with $d=5$ fitted by MMD to 20{,}000 draws from $\Dir(3,1,1,1,\half,2)$ reproduces the exact log-likelinesses of 200 held-out pairs with mean absolute error 0.100 (0.018), against 1.192 (0.035) for the same network before training; the correlation with the exact values is 0.996 (Figure~\ref{fig:invariance}a). The pushforward of a fitted generator can therefore represent a non-uniform measure on the whole simplex.

\subsection{Invariance of the Fisher volume}

Theorem~\ref{thm:area} predicts that injective generators with the same image yield the same likelinesses under the Fisher volume, and Proposition~\ref{prop:simplex} that, on the whole simplex, these are the $\Dir(\half)$ likelinesses. We test both claims on the 200 held-out pairs, first with the two exact parameterisations of Example~\ref{ex:alr} and then with the two generators fitted to $\Dir(1)$ and to $\Dir(3,1,1,1,\half,2)$; both have $d=N-1=5$, so their images are open subsets of the simplex.

For the exact parameterisations (Table~\ref{tab:invariance}, top) the pushforward likelinesses are far from Jeffreys' and from each other, whereas the Fisher-volume estimates converge to the $\Dir(\half)$ values: the error decreases from 0.101 to 0.013 for the ALR map and from 0.153 to 0.029 for the cubic map as $S$ grows from $2^{15}$ to $2^{21}$, and the estimated ratio $c_G$ approaches 1. The cubic map needs more draws because its volume element concentrates on thin regions of the latent space that the proposal visits rarely.

For the fitted generators (Table~\ref{tab:invariance}, bottom) the Fisher volume reduces the discrepancy between the two generators by a factor of about 3.5, but does not remove it. The ratio $c_G$ of Remark~\ref{rem:coverage} explains why: the two images cover at most about 53\% and 40\% of the Fisher volume of the simplex (exactly these fractions if the fitted generators are injective), and they are not the same set. The missing part lies, presumably, near the faces, which these generators do not reach and where the $\Dir(\half)$ density is largest. This agrees with Theorem~\ref{thm:area}: the Fisher volume removes the dependence on parameterisation, not the dependence on the set.

\subsection{Predictive risk with scarce data}

We now compare underlying sets on a structured process over $N=10$ ordered categories: 80\% of the distributions are unimodal profiles $f_i\propto\exp(-|i-m|/\tau)$ with uniform mode $m$ and $\tau\sim\mathcal U(0.4,1.5)$, and 20\% are $\Dir(2)$ draws. Two generators with $d=8$ are fitted, one by MMD on 20{,}000 distributions and one by maximum evidence on 20{,}000 integrams of size 20, without access to the distributions. Each is evaluated with its pushforward and with its Fisher volume. The baselines are Laplace's rule, Jeffreys' rule, mixtures of $K=5$ and $K=10$ Dirichlet distributions fitted by maximum evidence on the same integrams \cite{sjolander1996}, and an oracle finite set of $2^{16}$ draws from the true process. For 500 true distributions and integram sizes $n\in\{2,5,10,20,50,100\}$ we report the mean $\KL(f^*\|\lpt(h))$; the maximum-likelihood estimate is omitted because its divergence is infinite whenever a category is unobserved.

\begin{table}[t]
\centering
\small
\setlength{\tabcolsep}{4pt}
\begin{tabular}{lcccccc}
\toprule
Underlying set and measure & $n=2$ & $n=5$ & $n=10$ & $n=20$ & $n=50$ & $n=100$\\
\midrule
Laplace ($\Dir(1)$) & 0.618\,\sd{0.014} & 0.443\,\sd{0.006} & 0.305\,\sd{0.007} & 0.190\,\sd{0.003} & 0.089\,\sd{0.001} & 0.046\,\sd{0.000}\\
Jeffreys ($\Dir(\half)$) & 0.550\,\sd{0.010} & 0.374\,\sd{0.004} & 0.251\,\sd{0.005} & 0.155\,\sd{0.001} & 0.072\,\sd{0.000} & 0.038\,\sd{0.000}\\
\midrule
Dirichlet mixture, $K=5$ & 0.351\,\sd{0.011} & 0.211\,\sd{0.013} & 0.145\,\sd{0.005} & 0.100\,\sd{0.002} & 0.057\,\sd{0.002} & 0.035\,\sd{0.002}\\
Dirichlet mixture, $K=10$ & 0.327\,\sd{0.014} & 0.176\,\sd{0.014} & 0.108\,\sd{0.007} & 0.071\,\sd{0.002} & 0.044\,\sd{0.001} & 0.028\,\sd{0.001}\\
\midrule
Generative, MMD, pushforward & 0.321\,\sd{0.017} & 0.169\,\sd{0.017} & 0.100\,\sd{0.008} & 0.063\,\sd{0.004} & 0.035\,\sd{0.002} & 0.024\,\sd{0.003}\\
Generative, evidence, pushforward & \textbf{0.318}\,\sd{0.015} & \textbf{0.162}\,\sd{0.016} & \textbf{0.093}\,\sd{0.007} & \textbf{0.057}\,\sd{0.003} & \textbf{0.031}\,\sd{0.002} & \textbf{0.021}\,\sd{0.002}\\
\midrule
Generative, MMD, Fisher volume & 0.561\,\sd{0.012} & 0.360\,\sd{0.010} & 0.223\,\sd{0.006} & 0.126\,\sd{0.000} & 0.061\,\sd{0.002} & 0.038\,\sd{0.001}\\
Generative, evidence, Fisher volume & 0.581\,\sd{0.008} & 0.371\,\sd{0.004} & 0.218\,\sd{0.007} & 0.117\,\sd{0.004} & 0.052\,\sd{0.003} & 0.031\,\sd{0.002}\\
\midrule
Oracle (true process) & 0.318\,\sd{0.016} & 0.156\,\sd{0.017} & 0.080\,\sd{0.008} & 0.044\,\sd{0.003} & 0.019\,\sd{0.002} & 0.012\,\sd{0.002}\\
\bottomrule
\end{tabular}
\caption{Mean Kullback--Leibler risk of the L-point on the structured process ($N=10$, 500 true distributions), mean (standard deviation) over three seeds. Bold: best non-oracle estimate in each column. Fisher-volume rows are preliminary (effective sample size of the weights between 36 and 441).}
\label{tab:risk}
\end{table}

\begin{figure}[t]
\centering
\includegraphics[width=\textwidth]{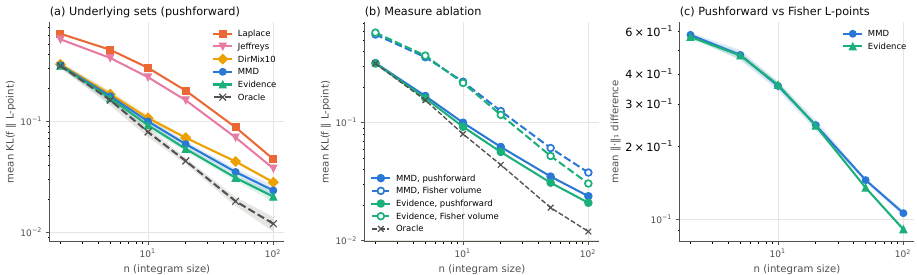}
\caption{(a) Risk of the L-point under different underlying sets with their pushforward measures; bands are $\pm$ one standard deviation over seeds. (b) The two generators evaluated with pushforward (solid) and Fisher volume (dashed). (c) Mean $\ell_1$ distance between the pushforward and Fisher-volume L-points of the same generator; it decreases with $n$, as Theorem~\ref{thm:asymp} predicts.}
\label{fig:risk}
\end{figure}

Table~\ref{tab:risk} and Figure~\ref{fig:risk} support four observations.
\begin{enumerate}
  \item With their pushforward measures, the learned sets give the lowest risk among non-oracle estimates at every $n$. At $n=2$ they are within 0.2\% of the oracle, and for $n\le 20$ their risk is between one half and one third of that of Laplace's rule and between 37\% and 58\% of that of Jeffreys' rule.
  \item The set fitted by maximum evidence, which never saw a distribution, is slightly better than the set fitted by MMD at every $n$. The ten-component Dirichlet mixture fitted to the same integrams is a strong baseline, close to the generative sets for small $n$ and 35\% worse at $n=100$.
  \item The gap between learned sets and oracle grows with $n$ in relative terms (0.021 against 0.012 at $n=100$). This is the irreducible risk of Corollary~\ref{cor:consequences}(ii): a learned set that does not contain the true distribution has a positive limiting risk.
  \item Evaluating the same generators with their Fisher volume raises the risk for small $n$ to the level of Jeffreys' rule (0.56 and 0.58 at $n=2$, against 0.55), and the difference shrinks with $n$: the $\ell_1$ distance between the pushforward and Fisher-volume L-points falls from about 0.58 at $n=2$ to about 0.10 at $n=100$ (Figure~\ref{fig:risk}c). The learned weights carry information that the geometric default discards, and their influence fades as data accumulate, in line with Theorem~\ref{thm:asymp}.
\end{enumerate}

\begin{table}[t]
\centering
\small
\begin{tabular}{lcccc}
\toprule
 & \multicolumn{2}{c}{$h$ from the structured process} & \multicolumn{2}{c}{$h$ from the uniform set}\\
\cmidrule(lr){2-3}\cmidrule(lr){4-5}
Alternative set & mean log BF & fraction $>0$ & mean log BF & fraction $>0$\\
\midrule
Generative, MMD, pushforward & $+3.98$\,\sd{0.04} & 0.80 & $-2.53$\,\sd{0.03} & 0.08\\
Generative, evidence, pushforward & $+4.09$\,\sd{0.03} & 0.80 & $-1.95$\,\sd{0.06} & 0.08\\
Generative, MMD, Fisher volume & $+1.39$\,\sd{0.08} & 0.83 & $-1.06$\,\sd{0.09} & 0.26\\
Dirichlet mixture, $K=10$ & $+3.77$\,\sd{0.08} & 0.76 & $-1.57$\,\sd{0.05} & 0.04\\
\bottomrule
\end{tabular}
\caption{Log Bayes factors of each alternative set against the uniform $\Dir(1)$ set, for integrams of size 20 ($N=10$, 500 integrams per source, three seeds).}
\label{tab:bayes}
\end{table}

The Fisher weights for these eight-dimensional sets are much more dispersed than for $N=6$: with $S=2^{17}$ draws their effective sample size is only between 36 and 441. The Fisher-volume rows of Table~\ref{tab:risk} and the corresponding row of Table~\ref{tab:bayes} are therefore preliminary; a run with $S=2^{21}$ draws is in progress and will replace them in the next version.

\subsection{Selecting the underlying set by evidence}

\begin{figure}[t]
\centering
\includegraphics[width=0.92\textwidth]{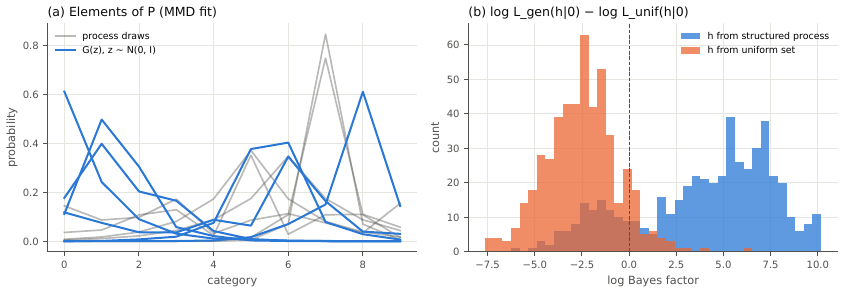}
\caption{(a) Six elements of the set learned by MMD (blue) and six draws from the structured process (grey). (b) Log Bayes factors of the MMD set against the uniform set, for integrams from each source (seed 0).}
\label{fig:bayes}
\end{figure}

Finally we compare each learned set with the uniform $\Dir(1)$ set by the log Bayes factor $\log L_{\mathrm{gen}}(h\mid 0)-\log L_{\mathrm{unif}}(h\mid 0)$, for 500 integrams of size 20 drawn from the structured process and 500 drawn from the uniform set (Table~\ref{tab:bayes}, Figure~\ref{fig:bayes}). With pushforward measures the learned sets are preferred for about 80\% of the structured integrams and rejected for more than 90\% of the uniform ones, with mean log Bayes factors of about $+4$ and between $-2.5$ and $-2$. With the Fisher volume the same MMD set is preferred less strongly on structured data and penalised less on uniform data (mean log Bayes factors $+1.39$ and $-1.06$): spreading the mass over the whole set brings it closer to the uniform alternative.

\section{Discussion}
\label{sec:discussion}

Likelinesses separate the choice of an underlying set from the choice of a measure on it. For generative sets the separation is concrete. The set is the image of the generator and can be learned from past distributions or past counts. The measure can be the pushforward, which the fitting criteria shape, or the Fisher volume, which depends only on the set (with its multiplicity) and on the statistical model. Theorem~\ref{thm:area} characterises the second through the area formula and Theorem~\ref{thm:asymp} shows that the two agree in the limit of many counts. In the experiments the learned weights appear to be worth keeping: with the caveat on the Fisher-volume estimates noted in Section~\ref{sec:numerical}, the pushforward gives lower predictive risk than the Fisher volume on the same set, and the advantage is a small-sample effect.

The Fisher volume is nevertheless useful in three ways. It is the measure to use when likelinesses must not depend on an arbitrary parameterisation, for instance when the set is described by hand, as in Lovegrove's examples, and several parameterisations are possible. It provides a geometric default when there are too few data to fit the measure but enough to fit the set. And its total mass gives, for generators of full latent dimension, an upper bound on the covered fraction of the simplex that is exact for injective generators.

Several questions remain open. Estimating the Fisher volume of higher-dimensional sets needs better proposals than a fixed Student-$t$; an encoder trained to approximate the volume element would serve, and the self-normalised estimator would keep the exact structure of Lemma~\ref{lem:structure}. Consistency of the maximum-evidence fit as the number of historical integrams grows is not established here. The theory assumes a compact set inside the open simplex, which the mixing parameter $\varepsilon$ guarantees and layer normalisation provides in practice, but not as a theorem. Finally, the pushforward and the Fisher volume, and measures between them, define a family of likelinesses on the same set (see below). Computational aspects of the estimator at larger scale are treated in a companion paper.

\paragraph{Imprecise base measures.} Replacing the single base measure by a family $\mathcal M$ of measures on $P$ turns each likeliness into an interval,
\[
  \underline L_{P}(g\mid h)=\inf_{\mu\in\mathcal M} L_{P,\mu}(g\mid h),\qquad
  \overline L_{P}(g\mid h)=\sup_{\mu\in\mathcal M} L_{P,\mu}(g\mid h).
\]
The width of this interval measures the sensitivity to the base measure, which the framework otherwise fixes, and can be reported separately from the uncertainty due to the data. Since $\mu\mapsto L_{P,\mu}(g\mid h)$ is a linear-fractional function of $\mu$, its extrema over the convex hull of $\mathcal M$ are attained at extreme points, so only the members of $\mathcal M$ need to be evaluated. Whether this width vanishes as the counts grow is not settled here: Theorem~\ref{thm:asymp} gives the limit for each measure separately, and uniformity over a family is a separate question. The calibration of such families, and their comparison with the imprecise Dirichlet model \cite{walley1996}, are left for future work.

\section*{Code availability}

The code that reproduces every table and figure (\texttt{likeliness\_gpu.py}, \texttt{run\_revstat.py}, \texttt{make\_tables.py}) is available from the author and will be deposited in a public repository. A full run takes about 20 minutes on a two-core CPU.

\bibliographystyle{plain}
\bibliography{refs}

@book{aitchison1986,
  author    = {John Aitchison},
  title     = {The Statistical Analysis of Compositional Data},
  publisher = {Chapman and Hall},
  address   = {London},
  year      = {1986}
}

@book{amari2000,
  author    = {Shun-ichi Amari and Hiroshi Nagaoka},
  title     = {Methods of Information Geometry},
  series    = {Translations of Mathematical Monographs},
  volume    = {191},
  publisher = {American Mathematical Society and Oxford University Press},
  year      = {2000}
}

@misc{ba2016,
  author       = {Jimmy Lei Ba and Jamie Ryan Kiros and Geoffrey E. Hinton},
  title        = {Layer normalization},
  howpublished = {\emph{arXiv preprint arXiv:1607.06450}},
  year         = {2016}
}

@article{berk1966,
  author  = {Robert H. Berk},
  title   = {Limiting behavior of posterior distributions when the model is incorrect},
  journal = {The Annals of Mathematical Statistics},
  volume  = {37},
  number  = {1},
  pages   = {51--58},
  year    = {1966}
}

@inproceedings{burda2016,
  author    = {Yuri Burda and Roger Grosse and Ruslan Salakhutdinov},
  title     = {Importance weighted autoencoders},
  booktitle = {International Conference on Learning Representations},
  year      = {2016}
}

@book{cencov1982,
  author    = {Nikolai N. {\v{C}}encov},
  title     = {Statistical Decision Rules and Optimal Inference},
  series    = {Translations of Mathematical Monographs},
  volume    = {53},
  publisher = {American Mathematical Society},
  year      = {1982}
}

@book{evans2015,
  author    = {Lawrence C. Evans and Ronald F. Gariepy},
  title     = {Measure Theory and Fine Properties of Functions},
  publisher = {CRC Press},
  address   = {Boca Raton},
  edition   = {revised},
  year      = {2015}
}

@book{federer1969,
  author    = {Herbert Federer},
  title     = {Geometric Measure Theory},
  publisher = {Springer},
  address   = {Berlin},
  year      = {1969}
}

@book{good1965,
  author    = {Irving John Good},
  title     = {The Estimation of Probabilities: An Essay on Modern {B}ayesian Methods},
  publisher = {MIT Press},
  address   = {Cambridge, MA},
  year      = {1965}
}

@article{gretton2012,
  author  = {Arthur Gretton and Karsten M. Borgwardt and Malte J. Rasch and Bernhard Sch{\"o}lkopf and Alexander Smola},
  title   = {A kernel two-sample test},
  journal = {Journal of Machine Learning Research},
  volume  = {13},
  pages   = {723--773},
  year    = {2012}
}

@article{jeffreys1946,
  author  = {Harold Jeffreys},
  title   = {An invariant form for the prior probability in estimation problems},
  journal = {Proceedings of the Royal Society of London. Series A},
  volume  = {186},
  number  = {1007},
  pages   = {453--461},
  year    = {1946}
}

@article{johnson1932,
  author  = {William Ernest Johnson},
  title   = {Probability: The deductive and inductive problems},
  journal = {Mind},
  volume  = {41},
  number  = {164},
  pages   = {409--423},
  year    = {1932}
}

@article{kass1996,
  author  = {Robert E. Kass and Larry Wasserman},
  title   = {The selection of prior distributions by formal rules},
  journal = {Journal of the American Statistical Association},
  volume  = {91},
  number  = {435},
  pages   = {1343--1370},
  year    = {1996}
}

@inproceedings{kingma2015,
  author    = {Diederik P. Kingma and Jimmy Ba},
  title     = {Adam: A method for stochastic optimization},
  booktitle = {International Conference on Learning Representations},
  year      = {2015}
}

@article{kleijn2012,
  author  = {B. J. K. Kleijn and A. W. van der Vaart},
  title   = {The {B}ernstein--von {M}ises theorem under misspecification},
  journal = {Electronic Journal of Statistics},
  volume  = {6},
  pages   = {354--381},
  year    = {2012}
}

@techreport{kong1992,
  author      = {Augustine Kong},
  title       = {A note on importance sampling using standardized weights},
  institution = {Department of Statistics, University of Chicago},
  number      = {348},
  year        = {1992}
}

@inproceedings{li2015,
  author    = {Yujia Li and Kevin Swersky and Richard Zemel},
  title     = {Generative moment matching networks},
  booktitle = {Proceedings of the 32nd International Conference on Machine Learning},
  pages     = {1718--1727},
  year      = {2015}
}

@techreport{lovegrove2015,
  author      = {Roger Lovegrove},
  title       = {Fundamentals of likelinesses},
  institution = {Lovegrove Mathematicals},
  month       = apr,
  year        = {2015},
  note        = {Available at \url{http://www.lovegrovemathematicalservices.com/}}
}

@techreport{lovegrove2016,
  author      = {Roger Lovegrove},
  title       = {Great likelinesses, release {B09}: User manual},
  institution = {Lovegrove Mathematicals},
  month       = mar,
  year        = {2016}
}

@misc{owen2013,
  author = {Art B. Owen},
  title  = {Monte Carlo Theory, Methods and Examples},
  year   = {2013},
  note   = {Online book, \url{https://artowen.su.domains/mc/}}
}

@inproceedings{robbins1956,
  author    = {Herbert Robbins},
  title     = {An empirical {B}ayes approach to statistics},
  booktitle = {Proceedings of the Third Berkeley Symposium on Mathematical Statistics and Probability},
  volume    = {1},
  pages     = {157--163},
  year      = {1956}
}

@article{sjolander1996,
  author  = {Kimmen Sj{\"o}lander and Kevin Karplus and Michael Brown and Richard Hughey and Anders Krogh and I. Saira Mian and David Haussler},
  title   = {Dirichlet mixtures: a method for improved detection of weak but significant protein sequence homology},
  journal = {Computer Applications in the Biosciences},
  volume  = {12},
  number  = {4},
  pages   = {327--345},
  year    = {1996}
}

@article{zabell1982,
  author  = {Zabell, Sandy L.},
  title   = {{W. E. Johnson's} ``sufficientness'' postulate},
  journal = {The Annals of Statistics},
  volume  = {10},
  number  = {4},
  pages   = {1090--1099},
  year    = {1982},
  doi     = {10.1214/aos/1176345975}
}

@article{diaconis1979,
  author  = {Diaconis, Persi and Ylvisaker, Donald},
  title   = {Conjugate priors for exponential families},
  journal = {The Annals of Statistics},
  volume  = {7},
  number  = {2},
  pages   = {269--281},
  year    = {1979},
  doi     = {10.1214/aos/1176344611}
}

@article{deblasi2013,
  author  = {De Blasi, Pierpaolo and Favaro, Stefano and Lijoi, Antonio and Mena, Ramsés H. and Prünster, Igor and Ruggiero, Matteo},
  title   = {Are {Gibbs}-type priors the most natural generalization of the {Dirichlet} process?},
  journal = {IEEE Transactions on Pattern Analysis and Machine Intelligence},
  volume  = {37},
  number  = {2},
  pages   = {212--229},
  year    = {2015},
  doi     = {10.1109/TPAMI.2013.217}
}

@article{decooman2008,
  author  = {De Cooman, Gert and Miranda, Enrique and Quaeghebeur, Erik},
  title   = {Representation insensitivity in immediate prediction under exchangeability},
  journal = {International Journal of Approximate Reasoning},
  volume  = {50},
  number  = {2},
  pages   = {204--216},
  year    = {2009},
  doi     = {10.1016/j.ijar.2008.03.010}
}

@article{decooman2015,
  author  = {De Cooman, Gert and De Bock, Jasper and Diniz, M{\'a}rcio Alves},
  title   = {Coherent predictive inference under exchangeability with imprecise probabilities},
  journal = {Journal of Artificial Intelligence Research},
  volume  = {52},
  pages   = {1--95},
  year    = {2015},
  doi     = {10.1613/jair.4490}
}

@article{walley1996,
  author  = {Walley, Peter},
  title   = {Inferences from multinomial data: learning about a bag of marbles},
  journal = {Journal of the Royal Statistical Society: Series B},
  volume  = {58},
  number  = {1},
  pages   = {3--57},
  year    = {1996}
}

\end{document}